\documentclass[12pt,a4paper]{article}

\usepackage[english]{babel}
\usepackage{fancyhdr}
\usepackage{amsmath}
\usepackage{amssymb}
\usepackage{amsfonts}
\usepackage{psfrag}
\usepackage{inputenc}
\usepackage{graphicx,wrapfig}
\usepackage[bf,footnotesize]{caption2}
\usepackage{cite}
\usepackage{orcidlink}

\usepackage{bm}
\usepackage[dvipsnames]{xcolor}

\newcommand{\Tr}{\mathrm{Tr}}

\newcommand{\beq}{\begin{equation}}
\newcommand{\eeq}{\end{equation}}
\newcommand{\bea}{\begin{eqnarray}}
\newcommand{\eea}{\end{eqnarray}}

\usepackage{setspace}
\newcommand\mybox[1]{\parbox[t]{0.75\textwidth}{%
    \setstretch{1.33}\raggedright$\displaystyle #1$}}

\begin{document}

\begin{titlepage}
	\begin{center}
	
		\vspace{2.0cm}
		{\Large\bf Nonrenormalization from degeneracy in scalar-tensor theories---Consistency of two-scale quadratic DHOST}
			
		\vspace{1.0cm}
		\renewcommand{\thefootnote}{\fnsymbol{footnote}}
		{\small \bf 
 			Leonardo G.~Trombetta\,\orcidlink{0000-0001-7345-5100} \footnote{E-mail:
 				\href{mailto:leonardo.trombetta@ib.edu.ar}{leonardo.trombetta@ib.edu.ar}}
		}
		
		\vspace{0.7cm}
		{\it\footnotesize
            Centro At\'omico Bariloche and Instituto Balseiro,\\ 
    S.C. de Bariloche, R\'io Negro, R8402AGP, Argentina
		}
		
		\vspace{0.9cm}
		\abstract{\noindent
        Scalar-tensor theories with higher-derivative (HD) interactions are of widespread use as modifications of gravity. Degeneracy conditions define a large class of theories known as DHOST containing exactly 2+1 degrees of freedom by preventing the emergence of the Ostrogradsky ghost at all energies. This allows to consider the HD operators to be suppressed by a second, lower scale, enabling classical nonlinear regimes with rich phenomenology, such as self-accelerating cosmology and screening mechanisms. Treating these theories as effective field theories (EFT), we study quantum corrections at 1-loop to assess the robustness of the degeneracy conditions and decide whether the nonlinear regimes can exist within the regime of validity. Our results show that, while a small detuning of the conditions is unavoidable, the mass of the ghost remains well above the scale of the interesting physics the EFT was set out to describe. This generalizes earlier results of Weakly-Broken Galilean invariance in the subclasses of Horndeski and GLPV theories to the full class of shift-symmetric quadratic DHOST theories.}
	\end{center}
\end{titlepage}
\renewcommand{\thefootnote}{\arabic{footnote}}
\setcounter{footnote}{0}

\tableofcontents

\section{Introduction}

Scalar-tensor theories have been extensively studied as low-energy modifications of the gravitational physics. The extra light degree of freedom (d.o.f.) introduces a wide variety of phenomenological effects that can be exploited to model e.g. dynamical Dark Energy (DE), or to simply put General Relativity (GR) to the test in strong-field environments such as black holes (BHs). As low-energy Effective Field Theories (EFTs) for gravity and a scalar---2+1 degrees of freedom---their action is in principle allowed to include general Higher-Dimensional (HD) operators. Oftentimes, the interesting physics enabled by the presence of the scalar require, or have as a side effect, the existence of a classical strong-field regime where the HD operators become as large as lower dimensional ones on certain backgrounds. Such is the case of nonlinear self-accelerating cosmologies \cite{Arkani-Hamed:2003pdi} and screening mechanisms \cite{Vainshtein:1972sx, deRham:2012fw, Babichev:2013usa}. For a consistent description in these situations, the onset energy scale must lie below the scale of new physics. For generic EFTs, this is usually not possible as these two scales are one and the same: when HD operators become dominant on a background, a new degree of freedom appears in the form of an Ostrogradsky ghost, signaling the edge of validity of the EFT. Thus, enabling a consistent strong-field regime requires the ghost to be absent.

The simplest formulation free of Ostrogradsky ghosts restricts the theory to have at most second-order equations of motion. In the absence of gravity, some examples include the canonical scalar field with a potential, $P(X)$ theories\footnote{With $X = g^{\mu\nu} \partial_\mu \phi \partial_\nu \phi$.}, or the Galileon \cite{Nicolis:2008in}. For the case of gravity plus a scalar, the most general such theory corresponds to Horndeski gravity \cite{Horndeski:1974wa}. In this construction, the action contains operators with up to two derivatives per field, but arranged in a precise way that prevents any higher-than-second-order terms from leaking into the field equations for both the scalar and the metric. General Relativity is contained as a subclass, as well as Brans-Dicke \cite{Brans:1961sx}, Generalized Galileons \cite{Deffayet:2009mn}, Kinetic Gravity Braiding \cite{Deffayet:2010qz, Pujolas:2011he}, scalar-Gauss-Bonnet \cite{Kobayashi:2011nu, Sotiriou:2013qea}, etc. The phenomenology is very rich and has been widely studied both in cosmology \cite{Bellini:2014fua, Baker:2017hug, Creminelli:2017sry, Ezquiaga:2017ekz, Sakstein:2017xjx, Noller:2020lav} and around black holes \cite{Babichev:2012re, Sotiriou:2014pfa, Doneva:2017bvd, Noller:2019chl, Babichev:2025ric}. 

A shift symmetry $\phi \to \phi + c$, with $c$ constant, allows to keep the scalar degree of freedom light without fine-tuning \cite{Burgess:2025vxs}, thus ensuring it can have a significant impact across a wide range of scales. Assuming this to be the case, a potential term $V(\phi)$ is then forbidden and the scalar can only couple to itself and to gravity through derivatives\footnote{A nontrivial shift-symmetric interaction without derivatives is exceptionally possible, i.e. $\phi \,\mathcal{G}$, with $\mathcal{G}$ the Gauss-Bonnet invariant.}. In this setup, strong-field regimes are possible below the cutoff when there is a separation of scales between operators of different mass dimension: those with two-derivatives are suppressed by a scale $\Lambda_3$---the cutoff---which is parametrically smaller than the scale $\Lambda_2$ suppressing the single-derivative operators,
\begin{eqnarray}
    \frac{(\partial \phi)^{2n}}{\Lambda_2^{4n-4}}, \qquad \frac{(\partial \phi)^{2n}}{\Lambda_2^{4n-4}} \frac{(\nabla \nabla \phi)^2}{\Lambda_3^{6}} .
\end{eqnarray}
These two types are both giving an $\mathcal{O}(1)$ contribution to the gravitational physics at a scale $M$ when 
\begin{eqnarray} \label{scales}
    \Lambda_2 = (M_P M)^{1/2} , \qquad \Lambda_3 = (M_P M^2)^{1/3} \, ,
\end{eqnarray}
where $M_P$ is the Planck mass. Such a hierarchy is usually not stable for a generic EFT, as quantum corrections tend to restore a single scale for both types of operators, bringing the EFT to a simple shift-symmetric model. Crucially, however, for the Horndeski action this separation of scales is in fact protected, along with the tunings among the class of two-derivative operators required to sustain the second-order character of the equations. This stems from the nonrenormalization properties associated to the Galileon symmetry $\phi \to \phi + b_\mu x^\mu + c $, where $b_\mu$ and $c$ are constant \cite{Nicolis:2004qq, Goon:2016ihr, Heisenberg:2019wjv}, which is only weakly broken by gravity \cite{Deffayet:2009wt} and operators with few derivatives, as controlled by $\Lambda_2$. Thus, suppressing the operators $(\partial \phi)^{2n}$ is technically natural as it makes the theory enjoy a Weakly Broken Galileon (WBG) invariance \cite{Pirtskhalava:2015nla}. 

The way this works in practice is as follows: individual HD operators give rise to dangerous quantum corrections to the $c_n (\partial \phi)^{2n}$ operators in the form of power-law divergences in the EFT cutoff $\Lambda_\text{UV} \leq \Lambda_3$, which, a priori, would erase the hierarchy by enhancing them up to the scale $\Lambda_3$. These come in two forms, i) purely-scalar loops, and ii) mixed graviton-scalar loops. The first class of loops does originate from individual HD operators, but owing to structure of the Horndeski action they cancel out when summed together, just as for flat-space Galileons. The second class of loops---those involving gravitons---are also potentially problematic as the large separation of scales $\Lambda_3 \ll \Lambda_2$ can overcome their $M_P$-suppression\footnote{For example the graviton-scalar loop correction to $(\partial \phi)^6$ has $\delta c_3/c_3 \sim \Lambda_2^8/M_P^2 \Lambda_3^6$, of $\mathcal{O}(1)$ for the case of Eq.~\eqref{scales}.} when scalars also run inside the loop. Nevertheless, these mixed loops end up not being possible at all due to the absence of the needed vertices, owing again to the Horndeski structure. The key takeaway of these existing results is that the same structure that leads to second order equations of motion, leads to a cancellation of large loop corrections to the WGB-breaking operators, thus preserving the hierarchy \eqref{scales}. The related question of whether the structure itself is protected, has a simpler answer: corrections to operators with more derivatives, including those that can give rise to an Ostrogradsky ghost, are naturally suppressed for a cutoff $\Lambda_\text{UV} \sim \Lambda_3$ without relying on any structural aspect of theory.

Requiring second-order equations of motion is actually too strict, and in fact healthy theories beyond Horndeski propagating 2+1 d.o.f. have been formulated: Gleyzes-Langlois-Piazza-Vernizzi (GLPV\footnote{Sometimes referred to as Beyond Horndeski.}) \cite{Gleyzes:2014dya} theories, and their full generalization the Degenerate Higher-order Scalar-Tensor (DHOST) theories \cite{BenAchour:2016cay, BenAchour:2016fzp}, specifically Class Ia. In these constructions, the action has a different structure which leads to higher-than-second order field equations, but with a degenerate kinetic operator that effectively removes the Ostrogradsky ghost in a non-trivial way. Perhaps unsurprisingly, DHOST class Ia theories can be obtained from the Horndeski action by an invertible dis-conformal transformation of the metric $g_{\mu\nu} \to A(\phi,X) g_{\mu\nu} + B(\phi, X) \partial_\mu \phi \,\partial_\nu \phi$, involving the scalar field and its gradient. This classical equivalence is broken by the coupling with matter as it singles out the Jordan frame, giving rise to distinct phenomenology. Many studies have explored these theories and generalized various results from Horndeski gravity, e.g. black-hole no-hair theorems \cite{Hui:2012qt, Babichev:2017guv, Creminelli:2020lxn}.

The radiative stability of a scaling like \eqref{scales} for these extended scalar-tensor theories is more subtle than in Horndeski. Ignoring the matter coupling one may be tempted to conclude it from the stability of WBG Hordeski, as scattering amplitudes are invariant under field redefinitions that preserve the asymptotic states. However, the off-shell Quantum Effective Action is known to differ---computations of the semi-classical evolution, field correlators, etc., or on non-asymptotically-flat backgrounds, can be sensitive to the choice of field variables. A formulation of a Covariant Quantum Effective Action \cite{Vilkovisky:1984st, DeWitt:1988dq} could be an interesting resolution but it remains a complex and open problem. Instead, a direct computation of quantum corrections in the field variables of interest is the safer approach, and sufficient to study the WBG invariance of the extended theories. Besides Horndeski, this has been so far attempted\footnote{At LO in $1/M_P^2$, so it is technically not enough when the scales $\Lambda_2$ and $\Lambda_3$ satisfy Eq.~\eqref{scales}, of interest e.g. in cosmology.} only for quartic GLPV \cite{Santoni:2018rrx}, i.e., the subclass of quadratic DHOST that is generated from quartic Horndeski with a purely disformal transformation. Here, nonrenormalization, in the sense of WBG invariance as described above, comes forth at a different level than the Horndeski case. Loops of the first class still see a cancellation among themselves as before, but those of the second class are now also possible, canceling against each other once summed. In this case, it was observed that these cancellations follow from the degeneracy conditions associated with quartic GLPV theory that ensure the removal of the Ostrogradsky ghost, in spite of the higher-order character of the field equations. This once again suggests a strong connection between these two aspects. One may wonder if this is also the case for the most general DHOST. To the best of our knowledge, a similar computation has not been done in such case.

In this work we consider a generic shift-symmetric action with HD operators that are quadratic in $\nabla\nabla \phi$ and satisfy the scalings $\eqref{scales}$. Our parametrization is general enough to contain quartic Horndeski, GLPV, and quadratic DHOST theories as subcases. We study the quadratic action for fluctuations around arbitrary backgrounds, which is central to both the analysis of the number of degrees of freedom, and the computation of the 1-loop Effective Action. As we will see, it is the principal symbol \cite{Sarbach:2012pr}, generically of order $4$, that holds the key to both the existence of the Ostrogradsky ghost and the large quantum corrections to the Galileon-breaking operators. Reducing its order, hence, resolves both. We construct a particular combination $\mathcal{S}$ of the components of the kinetic matrix for fluctuations $\mathbb{K}$ that concentrates all the scalar contributions---the potentially dangerous ones. We then show explicitly that the vanishing of the leading term in derivatives in this object corresponds to demanding three algebraic relations among the Lagrangian functions $f(X)$ and $\alpha_i(X)$'s  and that these are exactly the degeneracy conditions of quadratic DHOST theories. We carry this computation without assuming an expansion in $1/M_P$, thus maintaining validity even when the scales $\Lambda_2$ and $\Lambda_3$ follow Eq.~\eqref{scales}. One distinctive aspect of DHOST, is that the two classes of loops described before now generally do not cancel independently, but rather against each other. Interestingly, as our computation concerns only those terms with the most derivatives acting on the fluctuations, and consequently with the fewest on the background fields, it is unaffected by an eventual spacetime dependence of the latter. The main result is then valid also for inhomogeneous backgrounds, in agreement with what happens with the DHOST degeneracy conditions. We also discuss the apparent contradiction between a cutoff computation which gives rise to the potentially dangerous loop corrections, and one done by dimensional regularization, for which these are absent.

The paper is organized as follows, in Section~\ref{sec:generic} we write the action for a generic EFT for gravity and a scalar with the WBG scaling, without assuming any kind of degeneracy conditions. We study the quadratic action for fluctuations, from which we discuss the presence of the Ostrogradsky ghost and the large 1-loop quantum corrections, both pushing towards a low cutoff. Then in Section~\ref{sec:large-cutoff}, we look for the subset of theories which allow the cutoff to remain near the strong-coupling scale. We first overview the known examples, and then we prove that the most general such theories are exactly the quadratic DHOST family. We also touch upon the quantum stability of the degeneracy conditions themselves. We conclude with a brief discussion Section. Throughout the paper we use the $(-,+,+,+)$ metric signature convention.

\section{Generic higher-order scalar-tensor theories quadratic in $\nabla\nabla \phi$}\label{sec:generic}

Our starting point is a general action for a shift-symmetric scalar field $\phi$ and the metric $g_{\mu\nu}$ that contains up to second derivatives of $\phi$, but with the restriction of being even in powers of $\nabla\nabla \phi$, i.e., the scalar satisfies a $Z_2$ symmetry. The Horndeski sub-case would only contain $L_2$ and $L_4$. Following the parametrization of Ref.~\cite{BenAchour:2016cay}, and specifically of Ref~\cite{Santoni:2018rrx}, this action can be written as
\begin{eqnarray}\label{Generic-S}
 S[\phi,g] &=& \int d^4\!x \sqrt{-g}  \Biggl[ \Lambda_2^4 P(X) + M_P^2 f(X) R + \frac{\Lambda_2^4}{\Lambda_3^6} C^{\mu\nu,\rho\sigma}(X) \nabla_{\mu} \nabla_{\nu} \phi   \nabla_{\rho} \nabla_{\sigma} \phi \Biggr],
\end{eqnarray}
with $X \equiv g^{\mu\nu} \partial_\mu \phi \partial_\nu \phi$, and $C^{\mu\nu,\rho\sigma}(X)$ given by
\begin{eqnarray}
C^{\mu\nu,\rho\sigma} &=& \frac{\alpha_1(X)}{2}\frac{(\partial\phi)^2}{\Lambda_2^4} (g^{\mu\rho}g^{\nu\sigma}+g^{\mu\sigma}g^{\nu\rho}) + \alpha_2(X) \frac{(\partial\phi)^2}{\Lambda_2^4} g^{\mu\nu}g^{\rho\sigma} + \frac{\alpha_3(X)}{2\Lambda_2^4}\left(g^{\rho\sigma} \phi^\mu\phi^\nu  + g^{\mu\nu} \phi^\rho\phi^\sigma\right) \notag \\
&&+ \frac{\alpha_4(X)}{4\Lambda_2^4} \left(g^{\nu\sigma} \phi^\mu\phi^\rho  + g^{\mu\sigma} \phi^\nu\phi^\rho + g^{\nu\rho} \phi^\mu\phi^\sigma  + g^{\mu\rho} \phi^\nu\phi^\sigma\right) + \frac{\alpha_5(X)}{\Lambda_2^8}\phi^\mu \phi^\nu \phi^\rho \phi^\sigma   , \label{STT-2}
\end{eqnarray}
with $P(X)$, $f(X)$, and $\alpha_i(X)$'s are functions of $X/\Lambda_2^4$ with $\mathcal{O}(1)$ coefficients.

With the phenomenological motivations discussed in the introduction, the two-derivative HD operators are introduced here with a different---lower---scale $\Lambda_3$ than that of the single-derivative ones $\Lambda_2$. This allows the various HD operators to have sizable effects on the gravitational physics at the scale $M$: the operators in the first term of the action \eqref{Generic-S} are comparable to the Einstein-Hilbert term [the constant term in $f(X)$] when $\Lambda_2^4 = M_P^2 M^2$, while those in the last term of \eqref{Generic-S} do so when $\Lambda_3^3 = M_P M^2$. These are the scalings of Eq.~\eqref{scales}, and together imply a fixed relation between $\Lambda_2$ and $\Lambda_3$ given by
\begin{eqnarray}
    \Lambda_2^4 = M_P \Lambda_3^3 .
\end{eqnarray}
Since $\Lambda_3 \ll \Lambda_2$, it is naively expected that the theory has a cutoff $\Lambda_\text{UV} \lesssim \Lambda_3$, as this is the scale at which the HD contribution to the $2 \to 2$ scattering amplitude of $\phi$ particles,
\begin{eqnarray}
    \mathcal{M} \sim \left( \frac{E}{\Lambda_3} \right)^6   ,
\end{eqnarray}
becomes $\mathcal{O}(1)$, where $E$ is the energy, violating perturbative unitarity.

A generic theory like \eqref{Generic-S}, however, breaks down much before $\Lambda_3$ due to the appearance of the Ostrogradsky ghost with a mass $m_g \ll \Lambda_3$. 

\subsection{Quadratic action}

Both the existence of the Ostrogradsky ghost and the 1-loop quantum corrections are determined from the quadratic action for fluctuations $\phi = \bar{\phi} + \pi$, $g_{\mu\nu} = \bar{g}_{\mu\nu} + h_{\mu\nu}$,
\begin{eqnarray} \label{S-quadratic}
    S^{(2)} = \frac{1}{2} \int d^4\!x \sqrt{-\bar g} \, \Psi^{\rm T} \mathbb{K} \Psi   ,
\end{eqnarray}
where $\Psi = (\pi, h_{\mu\nu})$, and
\begin{eqnarray} \label{kineticmatrix}
    \mathbb{K}[\bar \Phi] =
    \begin{pmatrix}
     K_\pi & \mathcal{B}^{\alpha\beta} \\
     \mathcal{B}^{\mu\nu} & K_h^{\mu\nu,\alpha\beta}
 \end{pmatrix},
\end{eqnarray}
is the kinetic matrix, which is hermitian and a function of the background fields $\bar \Phi = \{ \partial_\mu \bar\phi , \bar g_{\mu\nu} \}$, collectively denoted as $\bar \Phi$, and their derivatives.

Both key aspects depend on the short-distance behavior of $\mathbb{K}$, and therefore are amenable to a treatment in which we may consider short wavelength fluctuations over slowly-varying backgrounds. We introduce the wave covector $k_{\mu}$ and perform the replacement $\partial_\mu \to i k_\mu$, such that in general $\mathbb{K}(x, k)$, where the $x$-dependence originates in the background quantities $\bar \Phi(x)$. We may then organize the components of the kinetic matrix in successive orders, 
\begin{eqnarray}
    K = \sum_{l,p} K^{(l,p)} , \qquad K^{(l,p)} \sim k^l \, \partial^p \bar \Phi ,
\end{eqnarray}
where $l$ are the powers of $k$, and $p$ the order in derivatives of the background quantities $\partial^p \bar \Phi = \{ \partial^{p+1} \bar \phi, \partial^p \bar g_{\mu\nu} \}$. In the kinetic terms we expect contributions from a single operator to go in decreasing powers of $k$ and increasing order in derivatives, as these result from trading derivatives acting on the fluctuations with derivatives acting on the background. Consequently, the leading orders have $p=0$ and will agree with the flat-space computations, while subleading terms will know about the spacetime curvature and $x$-dependent scalar field gradient through $\partial^p \bar \Phi$. As we will see, the former are all that we need for our purposes as they dominate in the UV. In a theory like \eqref{Generic-S}, from the $P(X)$ operators and the Einstein-Hilbert term $M_P^2 f(0) R$ one gets, schematically,
\begin{eqnarray}
    K_\pi|_{P(X)} = K_\pi^{(2,0)}, \qquad K_h|_{P(X)+EH} = K_h^{(2,0)} + K_h^{(0,2)} ,
\end{eqnarray}
while the HD operators $f(X)$ and $\alpha_i(X)$'s generically give rise up to $\mathcal{O}(k^4)$ contributions in the $\pi\pi$ sector, together with $\mathcal{O}(k^3)$ mixing terms, and $\mathcal{O}(k^2)$ corrections the the $hh$ sector,
\begin{eqnarray}
    K_\pi |_\text{HD} = K_\pi^{(4,0)} + K_\pi^{(2,2)} + \dots, \qquad \mathcal{B} |_\text{HD} = \mathcal{B}^{(3,0)} + \mathcal{B}^{(2,1)} + \dots , \qquad K_h |_\text{HD} = K_h^{(2,0)} + K_h^{(0,2)}. 
\end{eqnarray}
The leading parts in $k$, $K_\pi^{(4,0)}$, $\mathcal{B}^{(3,0)}$, and $K_h^{(2,0)}$ are shown explicitly in the Sec.~\ref{sec:DHOST}, Eqs.~\eqref{eq:Kpi}, \eqref{eq:B}, and \eqref{eq:Kh} respectively. The propagating modes are found by solving the characteristic equation $\det\mathbb{K}(x,k) = 0$. After gauge fixing, $K_h$ is invertible and we may write,
\begin{eqnarray} \label{detK-factor}
    \det\mathbb{K} = K_\mathcal{S} \det K_h ,
\end{eqnarray}
where 
\begin{eqnarray} \label{Shur-complement}
    K_\mathcal{S} = K_\pi - \mathcal{B} K_h^{-1} \mathcal{B} ,
\end{eqnarray}
is the Schur complement of $K_h$, a generally nonlocal and gauge dependent quantity, 
\begin{eqnarray}
     K_\mathcal{S} = \frac{\mathcal{S}}{\Delta_\xi(\bar X,n)} ,
\end{eqnarray}
where $\Delta_\xi(\bar X,n)$ is a global gauge-dependent factor that depends on $k$ only through $n_\mu = k_\mu/k$, its orientation\footnote{The anisotropy provided by the background scalar gradient $\partial_\mu \bar \phi$.}. This factor arises from the gauge fixed $K_h^{-1}$ and does not alter the physical roots of $K_\mathcal{S}$, which are the same as those of $\mathcal{S}$. To ensure it has nontrivial physical information, the gauge choice should be such that it leaves the scalar fluctuation $\pi$ dynamical. In that case, $\mathcal{S}$ isolates the higher derivatives into the scalar sector,
\begin{eqnarray}
    \mathcal{S} = \mathcal{S}^{(4,0)} + \mathcal{S}^{(2,0)} + \mathcal{S}^{(2,2)} ,
\end{eqnarray}
with $\mathcal{S}^{(4,0)}$ also ultralocal in the background fields, i.e. no derivatives of $\bar g_{\mu\nu}$ or $\partial_\mu \bar \phi$. This leading term is entirely due to the HD operators, $f$ and $\alpha_i$'s, and receives contributions only from
\begin{eqnarray}
    \mathcal{S}^{(4,0)} \propto K_\pi^{(4,0)} - \mathcal{B}^{(3,0)} [K_h^{(2,0)}]^{-1} \mathcal{B}^{(3,0)} .
\end{eqnarray}
The next two terms are second order in $k$, with $\mathcal{S}^{(2,0)}$ containing the $P(X)$ contributions, and $\mathcal{S}^{(2,2)}$ housing the subleading parts of the HD operators with two derivatives distributed on the background, e.g. $\bar{R}_{\mu\nu\rho\sigma}$, $(\nabla_\mu \nabla_\nu \bar\phi)^2$. There are no odd-in-k terms.

It is useful to organize these terms as follows
\begin{eqnarray} \label{S-explicit}
    \mathcal{S} = \frac{\Lambda_2^4}{\Lambda_3^6} Q^{\mu\nu\rho\sigma} k_\mu k_\nu k_\rho k_\sigma + Z^{\mu\nu} k_\mu k_\nu \equiv \frac{\Lambda_2^4}{\Lambda_3^6} Q(k) + Z(k)  ,
\end{eqnarray}
with $\frac{\Lambda_2^4}{\Lambda_3^6} Q(k) = \mathcal{S}^{(4,0)}$, and $Z(k) = \mathcal{S}^{(2,0)} + \mathcal{S}^{(2,2)}$.

\subsection{The ghost}

The scalar sector with effective dispersion relation $\mathcal{S} = 0$ is where now the Ostrogradsky ghost lives, associated with $Q(k) \neq 0$. To see this, let us write the propagator of the modes described by $\mathcal{S} = 0$ (or, equivalently $K_\mathcal{S} = 0$), for the particular case of zero spatial momentum $\bf{k}$ in the rest frame of an observer with 4-velocity $u^\mu$,
\begin{eqnarray}
    \frac{1}{\mathcal{S} ({\bf k} = 0)} = \frac{1}{Z(u)} \left( \frac{1}{\omega^2} - \frac{1}{\omega^2 - m_g^2} \right)   ,
\end{eqnarray}
where $\omega = - k_\mu u^\mu$ is the mode's energy, and, 
\begin{eqnarray}
    m_g = \frac{\Lambda_3^3}{\Lambda_2^2} \sqrt{ - \frac{Z(u)}{Q(u)}}   .
\end{eqnarray}
is the gap, i.e., the energy at rest $\omega({\bf k}=0)$. Note that due to breaking of Lorentz invariance, this is an observer dependent quantity. Assuming $Z(u) < 0$, $Q(u) > 0$, and both of $\mathcal{O}(1)$, we see that while the gapless mode has positive energy, the gapped one is inevitably a ghost with a real gap $m_g \sim \Lambda_3^3/\Lambda_2^2$. As a consequence, in order to avoid the ghost to be active within the regime of validity of the EFT we must take $\Lambda_\text{UV} \leq m_g$, and treat the $Q(k)$ contributions perturbatively. In this regime, $Z(k)$ is then the principal symbol and determines the propagation, i.e. $Z^{\mu\nu}$ plays the role of the (inverse) acoustic metric. The fact that the mass of the ghost $m_g$ is as low as $M$ when the scales $\Lambda_2$ and $\Lambda_3$ follow Eq.~\eqref{scales}, defeats the original purpose of the theory in describing physics at the very same scale $M$.

\subsection{Quantum corrections at 1-loop}

The Quantum Effective Action $\Gamma[\bar \phi, \bar g_{\mu\nu}] \equiv \Gamma[\bar \Phi]$ can be computed with the background field method by expanding the action in fluctuations $\Psi = (\pi, h_{\mu\nu})$ and integrating over them,
\begin{eqnarray}
    e^{i \Gamma[\bar \Phi]} = \int_\text{1PI} \mathcal{D} \Psi \, e^{i S[\bar \Phi + \Psi]} ,
\end{eqnarray}
where only bubble diagrams which are 1PI should be kept. The leading correction to the classical action $S[\bar \phi, \bar g_{\mu\nu}]$ in a loop expansion depends only on the quadratic action for the fluctuations \eqref{S-quadratic}. The 1-loop Effective Action then reads,
\begin{eqnarray} \label{1-loop-EA}
    \Gamma[\bar \Phi] &=& S[\bar \Phi] + \frac{i}{2} \Tr \log \mathbb{K}[\bar \Phi] - i \Tr \log K_\text{FP} .
\end{eqnarray}
It is through the dependence of $\mathbb{K}$ on the background fields $\bar \Phi$ that the quantum corrections modify the functional form of the tree level action. The last term the Fadeev-Popov ghost contribution, associated to gauge-fixing, which can be made to be $\bar\phi$ independent with the proper choice of gauge condition, e.g. De Donder, and therefore does not generate contributions to the $P(X)$ operators. Therefore, the second term is then where the relevant quantum corrections are located. With the decomposition \eqref{detK-factor}, we may split 
\begin{eqnarray}
     \Tr \log \mathbb{K} &=& \Tr \log K_\mathcal{S} + \Tr \log K_h \notag \\
     &=& \Tr \log \mathcal{S} + \Tr \log \tilde{K}_h ,     
\end{eqnarray}
which can be understood as integrating first over the gravitons, and then over the scalar fluctuations. In the second line we shifted $\Delta_\xi(\bar X,n)$ from $\mathcal{S}$ to $\det \tilde{K}_h \equiv \det K_h/\Delta_\xi$ for convenience. The contribution from $\tilde{K}_h$ contains a second-order operator and therefore it does not produce a significant correction. Indeed,
\begin{eqnarray} \label{graviton-loop}
    \Tr \log \tilde{K}_h &=& \int d^4 \! x \left[ \Lambda_\text{UV}^4 F_h(\bar X) + \Lambda_\text{UV}^2 \partial^2 F_h(\bar X) + \dots \right] ,
\end{eqnarray}
for some function $F_h$ of the background $\bar X/\Lambda_2^4$ with $\mathcal{O}(1)$ coefficients, and where we are cutting the momentum integral at $\Lambda_\text{UV}$. Generically, we expect these corrections to renormalize all the Wilson coefficients in $P(X)$, $f(X)$, and the $\alpha_i(X)$'s. However, for any cutoff below $\Lambda_3$ (which is the maximum allowed from the tree-level scattering), these corrections are very small,
\begin{eqnarray}
    \frac{\delta P(X)}{P(X)} \sim \frac{\Lambda_\text{UV}^4}{\Lambda_2^4} \ll 1 , \label{P-small-corr} \\
    \frac{\delta \alpha_i(X)}{\alpha_i(X)} \sim \frac{\Lambda_\text{UV}^2}{M_P^2} \ll 1 \label{HD-small-corr}  .
\end{eqnarray}
Both types are very much under control regardless of $\Lambda_\text{UV}$ being close to $m_g \sim M$ or even $\Lambda_3$.

The relevant physics for our discussion lies in the first term of Eq.~\eqref{1-loop-EA},
\begin{eqnarray}
    \Tr \log \mathcal{S} = \int d^4 \! x \int \frac{d^4 \!k}{(2\pi)^4} \log \left( \frac{Q(k)}{M^2} + Z(k) \right)  .
\end{eqnarray}
Considering again the momentum integral to be cut at $\Lambda_\text{UV}$ in Euclidean space, and following the EFT approach we treat the HD terms perturbatively,
\begin{eqnarray} \label{TrlogS}
    \Tr \log \mathcal{S} &=& \int d^4 \! x \left[ \int^{\Lambda_\text{UV}} \frac{d^4 \!k}{(2\pi)^4} \log \left( Z(k) \right) + \sum^{\infty}_{l=1} \int^{\Lambda_\text{UV}} \frac{d^4 \!k}{(2\pi)^4} \frac{1}{l} \left( -\frac{Q(k)}{M^2 Z(k)} \right)^l \right]  .
\end{eqnarray}
where each insertion of $Q(k)$ corresponds to a vertex from an HD operator. The first term the typical quantum correction associated to a second order operator in the metric $\mathcal{G}_{\mu\nu}$, defined as $\sqrt{-\mathcal{G}}[\mathcal{G}^{-1}]^{\mu\nu} = Z^{\mu\nu}$, and gives a result in terms of geometrical quantities of $\mathcal{G}_{\mu\nu}$ \cite{Birrell:1982ix}. The leading term is the quartic divergence,
\begin{eqnarray} \label{sqrtZ}
    \int d^4 \! x \sqrt{-\mathcal{G}} \Lambda_\text{UV}^4 = \int d^4 \! x \left[ \Lambda_\text{UV}^4 F_Z(\bar X, \nabla\nabla \bar \phi) + \Lambda_\text{UV}^2 \partial^2 F_Z(\bar X, \nabla\nabla \bar \phi) + \dots \right],
\end{eqnarray}
with $F_Z$ some function of $X/\Lambda_2^4$ and $\nabla\nabla \phi/\Lambda_3^3$ with $\mathcal{O}(1)$ coefficients, producing corrections again of the type \eqref{P-small-corr} and \eqref{HD-small-corr}. The second part of Eq.~\eqref{TrlogS} is instead of the form
\begin{eqnarray} \label{QC-tower}
    \int d^4 \! x \sum^{\infty}_{l=1} \int^{\Lambda_\text{UV}} \frac{d\Omega_3 d k}{(2\pi)^4} \frac{k^3}{l} \left( -\frac{Q^{\mu\nu\rho\sigma} n_\mu n_\nu n_\rho n_\sigma}{Z^{\alpha\beta} n_\alpha n_\beta} \frac{k^2}{M^2} \right)^l &=& \int d^4 \! x \, \Lambda_\text{UV}^{4} \sum^{\infty}_{l=1} \frac{\langle r(n)^l \rangle_{S_3}}{l(4+2l)} \left( \frac{\Lambda_\text{UV}}{M} \right)^{2l} \notag \\
    &&+ \dots,
\end{eqnarray}
where $n_{\mu} = k_\mu/k$, $\langle \cdot \rangle_{S^{d-1}}$ denotes the angular average, and 
\begin{eqnarray}
    r(n) = \frac{Q^{\mu\nu\rho\sigma} n_\mu n_\nu n_\rho n_\sigma}{Z^{\alpha\beta} n_\alpha n_\beta} .
\end{eqnarray}
This ratio is a function of the background quantities, and in particular they contain functions of $\bar X$ with $\mathcal{O}(1)$ coefficients. The ellipses denoting terms with more derivatives acting on the background.

The naive power-counting assumes the cutoff to be the strong coupling scale $\Lambda_3$, so let us entertain it for a moment and see what are the consequences. Since $M \ll \Lambda_3$, each insertion of the HD operators above contributes a factor $\Lambda_3^2/M^2 = (M_P/M)^{2/3}$, e.g. $\sim 10^{40}$ at $M = H$. This ever increasing quantum correction to the Galileon breaking operators $P(X)$ very quickly becomes larger than the tree level $\Lambda_2^4$. This is the usual argument concerning large quantum corrections, indicating that such an EFT is not consistent.

The resolution is to lower the cutoff down to $\Lambda_\text{UV} \leq M$, i.e. cut the EFT at the mass of the ghost. In this case, we obtain
\begin{eqnarray} \label{QC-cutoff-M}
    \Tr \log \mathcal{S}\Big|_{\Lambda_\text{UV} = M} &\sim& \int d^4 \! x \, M^4 F_\mathcal{S}(X)   .
\end{eqnarray}
In conclusion, quantum corrections are under control at the price of the EFT not being valid above the scale $M$, which defeats its original purpose. 

\subsubsection{Dimensional regularization}

It is worth discussing briefly what would be the result when using dimensional regularization instead of a cutoff. In the above computation, each insertion is instead a scaleless integral, and thus gives a vanishing contribution. This often leads to conclude that the Galileon breaking operators receive no corrections at all. This is of course not correct, and the result is nontrivial if one does not expand the logarithm. Keeping it in full, we have
\begin{eqnarray}
    \Tr \log \mathcal{S} &=& \int d^4 \! x \, \mu^{4-d} \int \frac{d^d \!k}{(2\pi)^d} \log \left( \frac{Q(k)}{M^2} + Z(k) \right) \notag \\
    &=& - \int d^4 \! x \, \frac{\Gamma(-d/2)}{(4\pi)^{d/2}} \mu^{4-d} M^d \left\langle r(n)^{-d/2}\right\rangle_{S^{d-1}}.
\end{eqnarray}
Expading in $d=4-2\epsilon$,
\begin{equation}
\Tr \log \mathcal{S} = - \int d^4 \! x \, \frac{M^4}{32\pi^2}\left[
\left(\frac{1}{\epsilon}+\frac{3}{2}-\gamma_E+\log\frac{4\pi\mu^2}{M^2}\right)
\left\langle r^{-2} \right\rangle_{S^3}
+ \left\langle r^{-2}\log r\right\rangle_{S^3}
\right]+\mathcal{O}(\epsilon).
\end{equation}
which is consistent with the cutoff estimate \eqref{QC-cutoff-M}, i $\Lambda_\text{UV} = M$, i.e. the mass of the ghost.

To summarize, the power-law divergences in the physical cutoff of an EFT are proxies for the corrections asociated to the new massive states entering at $\Lambda_\text{UV}$.

\section{Theories with a large (enough) cutoff}\label{sec:large-cutoff}

We have seen that, for the generic EFTs of the form \eqref{Generic-S}, if the HD operators are to give $\mathcal{O}(1)$ effects on the classical background at the scale $M$, this scale also becomes the mass of the Ostrogradsky ghost $m_g$. From the point of view of the 1-loop corrections, it is also required that the cutoff $\Lambda_\text{UV}$ be much lower than the strong-coupling scale $\Lambda_3$, lest the EFT becomes quantum-mechanically unstable. Both these aspects demand the EFT to stop being valid precisely at the scale of the interesting physics $M$.

Clearly, in order to push the cutoff $\Lambda_\text{UV}$ higher than $M$ while keeping the HD operators at the same size and preserving the WBG invariance, the ghost must be removed or made to be much heavier. This can be achieved by tuning the $k^4$ part of $\mathcal{S}$ in Eq.~\eqref{S-explicit}, to be very small without changing the overall size of the HD operators. Indeed, the mass of the ghost goes like $m_g^2 \sim M^2/Q $. At the special point $Q(k) = 0$ it becomes infinitely massive and it is formally removed. Previous results have shown for ``simple" cases of degenerate theories---subcases of quadratic DHOST---that also the large quantum corrections to the Galileon breaking operators cancel at 1-loop, maintaining WBG invariance with $\Lambda_\text{UV} \sim \Lambda_3$. We will first revisit these simple subcases to validate that $Q(k) = 0$, and then we will prove that most generally this condition corresponds to the quadratic DHOST theories \cite{BenAchour:2016cay}. We conclude this section by discussing whether the tuning required for $m_g^2 \gg \Lambda_3^6/\Lambda_2^4 = M^2$ is stable under quantum corrections.

\subsection{Known subcases}

The first case for which the notion of Weakly Broken Galilean invariance was introduced was Quartic Hordeski \cite{Pirtskhalava:2015nla}. Starting from the action \eqref{Generic-S}, this is the theory that satisfies the following conditions, noting $f = G_4$ as per usual, 
\begin{equation}
X\alpha_1 = -X\alpha_2 = 2 G_{4X} , \qquad \alpha_3 = -\alpha_4 = 0 . \qquad \text{(quartic Horndeski)}
\end{equation}
At the level of the quadratic action, it is easy to verify that these choices produce both 
\begin{eqnarray}
    K_\pi^{(4,0)} = 0, \qquad \mathcal{B}^{(3,0)} = 0, \qquad \text{(quartic Horndeski)}
\end{eqnarray}
implying that $\mathcal{S}^{(4,0)} = Q(k)/M^2 = 0$. The first of these equalities is exactly the Galileon combination that makes the scalar equation second order, while the second one removes the scalar-graviton mixing with 3 derivatives. As a consequence, the (linearized) equations of motion are second order---a fact that extends nonlinearly---and the Ostrogradsky ghost is absent.

From the point of view of the 1-loop corrections at leading order in derivatives of the background fields, which correct the Galileon breaking $P(X)$ operators, the condition $K_\pi^{(4,0)} = 0$ removes the scalar loops, and the $\mathcal{B}^{(3,0)} = 0$ eliminates the vertex needed to construct mixed scalar-graviton loops. Both cancellations together are again captured by $Q(k) = 0$, hence the tower of increasing corrections \eqref{QC-tower} crumbles. Nothing prevents taking the cutoff $\Lambda_\text{UV} \sim \Lambda_3$, and the theory with WBG invariance is stable.

The second case studied in this context was Quartic GLPV/Beyond Horndeski \cite{Santoni:2018rrx}. It corresponds to the choices
\begin{equation}
    \alpha_1 = -\alpha_2 = 2\alpha_3 = -2\alpha_4 , \qquad \text{(quartic GLPV)}
\end{equation}
where the standard notation has $\alpha_1 = F_4$. It should be noted that this concerns a single HD operator, but it can be considered in addition to the Quartic Horndeski ones, which supply in particular the kinetic term for gravitons. With these choices now
\begin{eqnarray}
    K_\pi^{(4,0)} = 0, \qquad \mathcal{B}^{(3,0)} \neq 0. \qquad \text{(quartic GLPV)}
\end{eqnarray}
Here the first condition is again the Galileon one, but the second allows now for higher order terms in the  equations of motion. This also implies that scalar-graviton quantum loops are now also possible. Nevertheless, the degeneracy comes in to ensure the Ostrogradsky ghost is not present \cite{Gleyzes:2014dya}, and that these loops also cancel once summed together \cite{Santoni:2018rrx}. To understand this from our perspective, we note that in Ref.~\cite{Santoni:2018rrx} it was shown that
\begin{eqnarray}
    [\mathcal{B}^{(3,0)}]^{\mu\nu} \mathcal{D}_{\mu\nu,\alpha\beta} [\mathcal{B}^{(3,0)}]^{\alpha\beta} = 0,
\end{eqnarray}
where $\mathcal{D}_{\mu\nu,\alpha\beta}$ is the GR graviton propagator in the De Donder gauge. This is nothing else than the leading term in a $1/M_P^2$ expansion of the general $\mathcal{B}^{(3,0)} [K_h^{(2,0)}]^{-1} \mathcal{B}^{(3,0)}$. Indeed, taking $K_h = M_P^2 \mathcal{D}^{-1} + \Lambda_2^8/\Lambda_3^6 \, W(X)$, with $W(X)$ a function with $\mathcal{O}(1)$ coefficients, then
\begin{eqnarray} \label{inv-Kh-MP-exp}
    [K_h^{(2,0)}]^{-1} = \frac{1}{M_P^2} \sum_{l=0}^\infty \left(-\frac{\Lambda_2^8}{M_P^2 \Lambda_3^6} \mathcal{D} \, W(X) \right)^l \,\, \mathcal{D} .
\end{eqnarray}
Therefore one can conclude, at LO in $1/M_P^2$, that once again $\mathcal{S}^{(4,0)} = Q(k)/M^2 = 0$. As we have discussed this removes both the ghost and the dangerous quantum corrections, and once more the WGB theory is stable with a large cutoff. 

There is a caveat to this last result for GLPV: when the scales satisfy Eq.~\eqref{scales}, $\Lambda_2^4 = M_P \Lambda_3^3$ and, formally, all orders in $1/M_P^2$ are of the same size in Eq.~\eqref{inv-Kh-MP-exp}. In this case it would be necessary to invert $K_h^{(2,0)}$ exactly to fully prove that $Q(k) = 0$.

\subsection{Most general case: quadratic DHOST}\label{sec:DHOST}

We are now interested in finding the most general theory for which $Q(k) = 0$. We will see that in fact these are three conditions. We start by writing the principal symbol of each piece of $\mathbb{K}$, that is, the leading term in number of derivatives acting on the fluctuations. For ease of notation, here we omit the overbar on the background quantities, and define $\phi_\mu = \partial_\mu \phi$. Explicitly,
\begin{eqnarray} \label{eq:Kpi}
    K_\pi^{(4,0)} &=& 2 (\alpha_1+\alpha_2) X k^4 + 2 (\alpha_3+\alpha_4) k^2 \frac{(k_\mu \phi^\mu)^2}{\Lambda_2^4} + 2 \alpha_5 \frac{(k_\mu \phi^\mu)^4}{\Lambda_2^8} , 
\end{eqnarray}
is the $\pi\pi$ kinetic operator,
\begin{eqnarray} \label{eq:B}
    [\mathcal{B}^{(3,0)}]^{\alpha\beta} &=& \left( \alpha_2 X k^2 + \frac{\alpha_3}{2} \frac{(k_\mu \phi^\mu)^2}{\Lambda_2^4} + 2f_X k^2 \right) (k_\nu \phi^\nu) g^{\alpha\beta} \notag \\
&& - \left( \frac{\alpha_3}{2} k^2 + \alpha_4 k^2 + \alpha_5 \frac{(k_\mu \phi^\mu)^2}{\Lambda_2^4} \right) (k_\nu \phi^\nu) \frac{1}{\Lambda_2^4} \phi^\alpha \phi^\beta \notag \\
&& - 2 \left( (\alpha_1+\alpha_2) X k^2 + \frac{\alpha_3}{2} \frac{(k_\mu \phi^\mu)^2}{\Lambda_2^4} \right) \phi^{(\alpha} k^{\beta)} + \left( \alpha_1 X - 2f_X \right) {(k_\mu \phi^\mu)} k^\alpha k^\beta ,
\end{eqnarray}
is the $\pi h_{\mu\nu}$ kinetic mixing term, and
\begin{eqnarray} \label{eq:Kh}
    && \hspace{-38pt} [K_h^{(2,0)}]^{\mu\nu,\alpha\beta}(k) \notag \\    
    &=& \left[ - \frac{k^2}{4} \Lambda_2^4 f + \frac{\alpha_1}{4} X (k_\rho \phi^\rho)^2 \right] T_1^{\mu\nu,\alpha\beta} + \frac{\alpha_1}{4} X k^2 T_2^{\mu\nu,\alpha\beta} + \frac{1}{2\Lambda_2^4} \left( \alpha_4 k^2 + \alpha_5 \frac{(k_\rho \phi^\rho)^2}{\Lambda_2^4} \right) T_3^{\mu\nu,\alpha\beta} \notag \\
    &&+ 
    \left[ \Lambda_2^4 f \frac{k^2}{2} + \frac{1}{2} \alpha_2 X (k_\rho \phi^\rho)^2 \right] T_4^{\mu\nu,\alpha\beta} 
    - \left( f_X k^2 + \frac{\alpha_3}{4} \frac{(k_\rho \phi^\rho)^2}{\Lambda_2^4} \right) T_5^{\mu\nu,\alpha\beta} \notag \\
    &&- \frac{\alpha_1}{4} X (k_\rho \phi^\rho) T_6^{\mu\nu,\alpha\beta} + \frac{\alpha_3}{4\Lambda_2^4} (k_\rho \phi^\rho) T_7^{\mu\nu,\alpha\beta}
    + \frac{\Lambda_2^4 f}{4} T_8^{\mu\nu,\alpha\beta} + f_X T_9^{\mu\nu,\alpha\beta} \notag \\
    &&+ \left( \frac{\alpha_1}{4} + \frac{\alpha_2}{2} \right) X T_{10}^{\mu\nu,\alpha\beta} - \frac{\Lambda_2^4 f}{2} T_{13}^{\mu\nu,\alpha\beta} - \frac{\alpha_2}{2} X (k_\rho \phi^\rho) T_{14}^{\mu\nu,\alpha\beta} , 
\end{eqnarray}
is the $h_{\mu\nu} h_{\alpha\beta}$ kinetic operator. The basis of $T_i^{\mu\nu,\rho\sigma}$ tensors is given in the Appendix~\ref{app:tensors}. We add a De Donder-type gauge fixing term $\mathcal{L}_\text{gf} = -\frac{1}{2\xi} G_\nu G^\nu$, with $G_\nu = \partial^\mu h_{\mu\nu} - \frac{1}{2}\partial_\nu h$, which is chosen to be $X$ independent, and involve only $h$ and not $\pi$. In this way, it only contributes to $K_h^{(2,0)}$ as
\begin{eqnarray}
    [K_\text{gf}^{(2,0)}]^{\mu\nu,\alpha\beta}(k) = - \frac{k^2}{4\xi} T_4^{\mu\nu,\alpha\beta} - \frac{1}{4\xi} T_8^{\mu\nu,\alpha\beta} + \frac{1}{2\xi} T_{13}^{\mu\nu,\alpha\beta}   .
\end{eqnarray}
To proceed in computing $\mathcal{S}$, we must in principle invert the gauge-fixed $K_h^{(2,0)}$, a $10 \times 10$ matrix, acting on the 10 components of a generic $h_{\mu\nu}$. This is, however, not necessary. We can instead use the structure provided by the background quantities $g_{\mu\nu}$ and $\phi_\mu$, together with the momentum $k_\mu$, to decompose the metric fluctuation $h_{\alpha\beta}$ into four (4) scalar, two (2) transverse vector, and two (2) transverse-traceless (TT) tensor components, classified according to the residual $SO(2)$ symmetry of the 2-plane transverse to both $\phi_\mu$ and $k_\mu$. In this decomposition, $K_h^{(2,0)}$ is accordingly block diagonal. Moreover, the scalar fluctuation $\pi$ can only couple, at the level of the principal symbol, with the scalar part of $h_{\mu\nu}$, or in other words, $\mathcal{B}^{(3,0)}$ has nontrivial components only in the scalar sector of $h_{\alpha\beta}$. These two facts vastly reduce the complexity of computing $\mathcal{S}$, by only requiring to invert the $4 \times 4$ scalar part of the gauge-fixed $K_h^{(2,0)}$. We will now proceed with this computation.

Assuming $k_\mu$ and $\phi_\mu$ nondegenerate and non-null, we define $q_\mu$ as the part of $k_\mu$ orthogonal to $\phi_\mu$,
\begin{eqnarray}
    q_\mu = k_\mu - \frac{k_\nu \phi^\nu}{X} \phi_\mu   ,
\end{eqnarray}
then, we can construct the projector into the 2-plane orthogonal to both
\begin{eqnarray}
    \sigma_{\mu\nu} = g_{\mu\nu} - \frac{\phi_\mu \phi_\nu}{X} - \frac{q_\mu q_\nu}{q^2}   ,
\end{eqnarray}
with $q^2 = k^2 - \frac{(k_\mu \phi^\mu)^2}{X}$. With this we define 4 scalar projectors,
\begin{eqnarray}
    P_A^{\alpha\beta} = \frac{\phi^\alpha \phi^\beta}{X} , \qquad P_B^{\alpha\beta} = \frac{\phi^{(\alpha} q^{\beta)}}{q^2} , \qquad P_L^{\alpha\beta} = \frac{q^\alpha q^\beta}{q^2} , \qquad P_T^{\alpha\beta} = \frac{1}{2} \sigma^{\alpha \beta} ,
\end{eqnarray}
and their dual projectors with lower indices, satisfying $P_I^{\alpha\beta} e^J_{\alpha\beta} = \delta_I{}^J$,
\begin{eqnarray}
    e^A_{\alpha\beta} = \frac{\phi_\alpha \phi_\beta}{X}, \qquad e^B_{\alpha\beta} = \frac{2 \phi_{(\alpha} q_{\beta)}}{X}, \qquad e^L_{\alpha\beta} = \frac{q_\alpha q_\beta}{q^2} , \qquad e^T_{\alpha\beta} = \sigma_{\alpha \beta} .
\end{eqnarray}
For completeness we may also write the two vector projectors
\begin{eqnarray}
    P_\phi^{\lambda,\alpha\beta} = \sigma^{\lambda (\alpha} \phi^{\beta)} , \qquad P_q^{\lambda,\alpha\beta} = \sigma^{\lambda (\alpha} q^{\beta)} , 
\end{eqnarray}
and finally the TT tensorial projector,
\begin{eqnarray}
    P_{TT}^{\mu\nu,\alpha\beta} = \sigma^{\mu (\alpha} \sigma^{\beta) \nu} - \frac{1}{2} \sigma^{\mu\nu} \sigma^{\alpha\beta}   .
\end{eqnarray}
Notice that here we define transversality with respect to the $\phi_\mu$-$k_\mu$ plane, and therefore the trace that needs to be removed is with $\sigma^{\alpha\beta}$ and a corresponding factor $1/2$.

As mentioned, the mixing term $\mathcal{B}^{(3,0)}$ only talks to the scalar part of $h_{\alpha\beta}$, as it is structurally orthogonal to the vector and tensor parts, while the $K_h^{(2,0)}$ operator is accordingly block diagonal in each of the scalar, transverse vector, and transverse-traceless tensor sectors. For this reason, we focus only on the $4 \times 4$ scalar part of the gauge fixed $K_h^{(2,0)}$, with components
\begin{eqnarray}
    \mbox{$K^{IJ} \equiv e^I_{\mu\nu} [K_h^{(2,0)}]^{\mu\nu,\alpha\beta} e^J_{\alpha\beta}$},
\end{eqnarray}
with $I,J = \{A,B,L,T\}$ run over the scalar components. Explicitly,
\begin{eqnarray}
    K^{AA} &=& \frac{1}{4} {\left(4 X^{2} \alpha_{1} + 2 X^{2} \alpha_{4} - 8 X f_X - \frac{1}{\xi}\right)} k^{2} \notag \\
    &&+ \frac{1}{2} {\left(X^{2} \alpha_{5} - X \alpha_{1} + X \alpha_{2} + X \alpha_{3} + 4 f_X\right)} (k_\mu \phi^\mu)^{2} , \\
    K^{AB} &=& -\frac{1}{2X} {\left(2   X \alpha_{2} + X \alpha_{3} + 4 f_X \right)} \left[ - X k^{2} (k_\mu \phi^\mu) + (k_\mu \phi^\mu)^{3} \right] , \\
    K^{AL} &=& \frac{k^{2}}{4   \xi} -\frac{1}{4}   {\left(2   X \alpha_{2} + X \alpha_{3} + 4   f_X\right)} (k_\mu \phi^\mu)^{2} , \\
    K^{AT} &=& - \frac{1}{2}   {\left(4   X f_X - 2   f + \frac{1}{\xi}\right)} k^{2} -\frac{1}{2}   {\left(2   X \alpha_{2} + X \alpha_{3} + \frac{2   f}{X} - \frac{2}{X \xi}\right)} (k_\mu \phi^\mu)^{2} , \\
    K^{BB} &=& {\left(2   X \alpha_{1} + 2   X \alpha_{2} - \frac{1}{X \xi}\right)} k^{4} - {\left(4   \alpha_{1} + 4   \alpha_{2} - \frac{1}{X^{2} \xi}\right)} k^{2} (k_\mu \phi^\mu)^{2} \notag \\
    &&+ \frac{2}{X} {\left(\alpha_{1} + \alpha_{2} \right)} (k_\mu \phi^\mu)^{4} , \\
    K^{BL} &=& {\left(\alpha_{1} + \alpha_{2}\right)} \left[- X k^{2} (k_\mu \phi^\mu) + (k_\mu \phi^\mu)^{3} \right] , \\
    K^{BT} &=& 2 {\left( \alpha_{2} + \frac{f}{X^2} - \frac{1}{X^2 \xi}\right)} \left[ - X k^{2} (k_\mu \phi^\mu) +  (k_\mu \phi^\mu)^{3} \right] , \\
    K^{LL} &=& - \frac{k^{2}}{4 \xi} + \frac{X}{2}   {\left( \alpha_{1} + \alpha_{2}\right)} (k_\mu \phi^\mu)^{2} , \\
    K^{LT} &=& \frac{k^{2}}{2 \xi} + {\left(X \alpha_{2} + \frac{f}{X} - \frac{1}{X \xi}\right)} (k_\mu \phi^\mu)^{2} ,
\end{eqnarray}
and the remaining components are related by symmetry, $K^{IJ} = K^{JI}$. From the above it is possible to compute the inverse block $K^{-1}_{IJ}$.

Similarly, the mixing term $\mathcal{B}^{(3,0)}$ can also be projected into the scalar sector of the graviton as
\begin{eqnarray}
    \mathcal{B}^I \equiv [\mathcal{B}^{(3,0)}]^{\alpha\beta} e^I_{\alpha\beta} ,
\end{eqnarray}
whose components read,
\begin{eqnarray}
    \mathcal{B}^A &=& - \frac{1}{2}   {\left(4   X \alpha_{1} k^{2} + 2   X \alpha_{2} k^{2} + X \alpha_{3} k^{2} + 2   X \alpha_{4} k^{2} - 4   \mathit{f_X} k^{2}\right)} (k_\mu \phi^\mu) \notag \\
    &&-\frac{1}{2}   {\left(2   X \alpha_{5} - 2   \alpha_{1} + \alpha_{3} + \frac{4   \mathit{f_X}}{X}\right)} (k_\mu \phi^\mu)^{3}    , \\
    \mathcal{B}^B &=& -2 X   {\left( \alpha_{1} + \alpha_{2}\right)} k^{4} + {\left(4   \alpha_{1} + 2   \alpha_{2} - \alpha_{3} - \frac{4   \mathit{f_X} }{X}\right)} k^{2} (k_\mu \phi^\mu)^{2} \notag\\
    &&- {\left(\frac{2   \alpha_{1}}{X} - \frac{\alpha_{3}}{X} - \frac{4   \mathit{f_X}}{X^{2}}\right)} (k_\mu \phi^\mu)^{4}   , \\
    \mathcal{B}^L &=& X {\left(\alpha_{1} + \alpha_{2} \right)} k^{2} (k_\mu \phi^\mu) -\frac{1}{2} {\left(2   \alpha_{1} - \alpha_{3} - \frac{4   \mathit{f_X}}{X}\right)} (k_\mu \phi^\mu)^{3}   , \\
    \mathcal{B}^T &=& 2   {\left(X \alpha_{2} k^{2} + 2   \mathit{f_X} k^{2}\right)} (k_\mu \phi^\mu) + \alpha_{3} (k_\mu \phi^\mu)^{3}   .   
\end{eqnarray}
Finally, the effective scalar dispersion relation $K_\mathcal{S}$ \eqref{Shur-complement}, can be expressed as
\begin{eqnarray}
    K_\mathcal{S} = K_\pi - \mathcal{B}^I K^{-1}_{IJ} \mathcal{B}^J .
\end{eqnarray}
With the expressions above we only obtain the leading order in $k$, that is $K_\mathcal{S}^{(4,0)} = \mathcal{S}^{(4,0)}/\Delta_\xi(X,n)$, from which we obtain $Q(k)/M^2 = \mathcal{S}^{(4,0)}$. The gauge dependent denominator $\Delta_\xi(X,n)$ can now be computed in terms of the determinant of the scalar block of $K^{(4,0)}$, namely
\begin{eqnarray}
    \Delta_\xi(X,n) = -\frac{16 X \xi^{2}}{k^{8} q^{2}} \det K_{IJ} ,
\end{eqnarray}
shown explicitly in Appendix~\ref{app:Delta-denom}.

The above procedure leads to the following expression for the principal symbol of the effective scalar dispersion relation $\mathcal{S}$,
\begin{eqnarray}
    Q(k) = D_0(X) k^4 - D_1(X) k^2  (k_\mu \phi^\mu)^2 + D_2(X) (k_\mu \phi^\mu)^4 ,
\end{eqnarray}
where, explicitly
\begin{eqnarray}
    D_0(X) &=& -4 X {\left(\alpha_{1} + \alpha_{2}\right)} {\left(2   X^{2} \alpha_{1} f + X^{2} \alpha_{4} f - 8   X^{2} \mathit{f_X}^{2} + 4   X f \mathit{f_X} - 2   f^{2}\right)}   , \\
    D_1(X) &=& \mybox{4   {\left[X^{4} {\alpha_1}^{2} + 3   X^{4} {\alpha_1} {\alpha_2} - 4   X^{2} {\alpha_2} f - 2   f^{2}\right]} {\alpha_4} + 8   X^{4} {\alpha_1}^{3} + 24   X^{4} {\alpha_1}^{2} {\alpha_2} + 4   X^{3} {\alpha_1} {\alpha_5} f + 4   X^{3} {\alpha_2} {\alpha_5} f - 16   X^{3} {\alpha_1}^{2} {f_X} - 80   X^{3} {\alpha_1} {\alpha_2} {f_X} - 16   X^{3} {\alpha_1} {\alpha_3} {f_X} - 4   X^{2} {\alpha_1}^{2} f - 16   X^{2} {\alpha_1} {\alpha_2} f + 12   X^{2} {\alpha_1} {\alpha_3} f - X^{2} {\alpha_3}^{2} f + 64   X^{2} {\alpha_2} {f_X}^{2} - 16   X {\alpha_1} f {f_X} + 32   X {\alpha_2} f {f_X} + 8   X {\alpha_3} f {f_X} - 8   {\alpha_3} f^{2} + 48   f {f_X}^{2}   , } \\
    D_2(X) &=& \mybox{- 4   {\left[X^{4} {\alpha_1}^{2} + 3   X^{4} {\alpha_1} {\alpha_2} - 4   X^{2} {\alpha_2} f - 2   f^{2}\right]} {\alpha_5} + 4   X^{3} {\alpha_1}^{3} + 8   X^{3} {\alpha_1}^{2} {\alpha_2} - 4   X^{3} {\alpha_1}^{2} {\alpha_3} + 3   X^{3} {\alpha_1} {\alpha_3}^{2} - 16   X^{2} {\alpha_1}^{2} {f_X} - 32   X^{2} {\alpha_1} {\alpha_2} {f_X} + 8   X^{2} {\alpha_1} {\alpha_3} {f_X} + 8   X {\alpha_1} {\alpha_3} f - 4   X {\alpha_3}^{2} f + 16   X {\alpha_1} {f_X}^{2} + 32   X {\alpha_2} {f_X}^{2} - 16   {\alpha_3} f {f_X}  .}
\end{eqnarray}
Note that, crucially, $D_0(X)$, $D_1(X)$, and $D_2(X)$ are gauge-independent. Then, condition of vanishing $Q(k)$ for any $k_\mu$ implies three independent conditions,
\begin{eqnarray}
    D_0(X) = 0, \qquad D_1(X) = 0, \qquad D_2(X) = 0   ,
\end{eqnarray}
which coincide exactly with the quadratic DHOST degeneracy conditions in Ref.~\cite{BenAchour:2016cay}, although here we have obtained them covariantly instead of through a 3+1 ADM decomposition. This is the main technical result of this paper.

This result proves that the absence of the Ostrogradsky ghost in quadratic DHOST is also responsible for the cancellation of large quantum corrections, as both facts are consequence of the vanishing of $Q(k)$. Therefore, quadratic DHOST theory can be set to the WGB scalings \eqref{scales} and enable the HD operators to have sizable effects at the scale $M$, all the while keeping the cutoff at the much larger strong-coupling scale $\Lambda_3$. The previous known results now fit in this more general one, as both quartic Horndeski and quartic GLPV are both particular cases of the quadratic DHOST action. Moreover, the result above is valid at all orders in $1/M_P^2$, and in this way it is more general even when specialized to the GLPV case. Interestingly, these results do not require any information from the subleading part $Z(k)$, and therefore do not track the derivatives of the background fields $g_{\mu\nu}$ and $\phi_\mu$, making them also valid in curved/nontrivial backgrounds.

\subsection{Quantum stability of the tuning $m_g \gg M$}

It is important to discuss whether the tuning required for $m_g^2 \gg \Lambda_3^6/\Lambda_2^4 = M^2$, i.e. $|Q(k)| \ll 1$, is stable under quantum corrections. In the absence of quartic $k$ terms, the quantum corrections with a cutoff are simply due to $Z(k)$ as given by Eq.~\eqref{sqrtZ},
\begin{eqnarray} \label{QC-deg}
    \Tr \log \mathcal{S} = \int d^4 \! x \left[ \Lambda_\text{UV}^4 F_Z(X, \nabla\nabla \phi) + \Lambda_\text{UV}^2 \partial^2 F_Z(X, \nabla\nabla \phi) + \dots \right],
\end{eqnarray}
with $F_\mathcal{S}$ some function of $X/\Lambda_2^4$ and $\nabla\nabla \phi/\Lambda_3^3$ with $\mathcal{O}(1)$ coefficients. Here $Z^{\mu\nu}$ contains two types of contributions: i) those from $P(X)$, which have at most one derivative per background field, and ii) those stemming from the $f$ and $\alpha_i$ operators. Both types give rise to terms in \eqref{QC-deg} containing $\bar{R}_{\mu\nu\rho\sigma}$, $(\nabla_\mu \nabla_\nu \bar\phi)^2$ in various contractions. When compared to the tree-level operators, these are under control
\begin{eqnarray}
    \frac{\delta \alpha_i(X)}{\alpha_i(X)} \sim \frac{\Lambda_\text{UV}^4}{\Lambda_2^4} \ll 1   .
\end{eqnarray}
Generically, however, these corrections are not structurally forbidden to generate $\delta Q(k) \neq 0$, thus detuning the condition $Q(k) = 0$ at the quantum level,
\begin{eqnarray}
    \delta \left( \frac{Q(k)}{m_g^2} \right) \sim \frac{\Lambda_\text{UV}^4}{\Lambda_3^6} k^4   .
\end{eqnarray}
This means that having $Q(k) = 0$ at tree-level, i.e. an infinitely massive ghost, is fine tuned. Instead, the coefficient should be at least as large as the size of the quantum correction above, or equivalently, the mass of the ghost cannot be arbitrarily large,
\begin{eqnarray}
    m_g^2 \lesssim \Lambda_3^6/\Lambda_\text{UV}^4   .
\end{eqnarray}
Since the EFT should be cut at $\Lambda_\text{UV} \lesssim m_g$, then the consistent choice that maximizes $\Lambda_\text{UV}$ is
\begin{eqnarray}
    \Lambda_\text{UV} = \Lambda_3 = m_g   .
\end{eqnarray}

\section{Discussion}

We have discussed scalar tensor EFTs with WBG invariance. This is the subclass of EFTs propagating a massless spin 2 graviton and a shift-symmetric scalar, where the HD operators are enhanced and give $\mathcal{O}(1)$ contributions to the gravitational dynamics at some scale M. This may be the Hubble scale, or much higher (in energy) astrophysical scales. 

We first considered a generic EFT with the WBG power counting \eqref{scales}, but otherwise no particular structure. By focusing on the kinetic operator of the coupled system of scalar and gravitational fluctuations around arbitrary backgrounds, we were able to uncover the deep link between the presence of the Ostrogradsky ghost and large 1-loop corrections that spoil the WBG hierarchy. In reality, the quantum corrections are never large once the ghost is recognized to appear with a mass of order $M$, much below the naive cutoff $\Lambda_3$, effectively reducing it. Such a generic EFT is then useless to describe the physics at the intended scale of interest $M$.

We then showed that quadratic DHOST degeneracy conditions emerge precisely from the requirement of those large quantum corrections not being present. This generalizes previous results which showed that the quartic Horndeski structure forbids such large 1-loop corrections to the Galileon-breaking operators \cite{Pirtskhalava:2015nla}. It also extends what was shown for quartic GLPV \cite{Santoni:2018rrx} to all orders in $1/M_P^2$. As a consequence, theories with WBG invariance are robust provided the Ostrogradsky ghost is removed. Corrections to the structure that ensures this are then naturally suppressed as well, but not entirely absent. This implies the ghost is not totally removed, but can be consistently kept at the strong-coupling scale $\Lambda_3$.

The connection between the Ostrogradsky ghost and large 1-loop corrections is rooted in the fact that both aspects are a statement about the order in $k$, the wave-covector, of the characteristic kinetic polynomial $\det \mathbb{K}$. The key step to make this evident is the factorization \eqref{detK-factor}, from which we obtain the effective scalar kinetic operator $K_\mathcal{S}$. This is nothing more than the effective scalar quadratic action after integrating out the gravitons,
\begin{eqnarray}
    e^{\frac{i}{2} \int d^4 \! x \, \pi K_\mathcal{S} \pi} = \int_\text{1PI} \mathcal{D} h_{\mu\nu} \, e^{\frac{i}{2} \int d^4 \! x \, \Psi \mathbb{K} \Psi} .
\end{eqnarray}
In this form, then, it is clear that the condition $K_\mathcal{S}^{(4,0)} \propto Q(k) = 0$ reduces the order of $\det \mathbb{K}$, thus reducing both the number of d.o.f., and the degree of divergence of the 1-loop quantum corrections. The way this condition gets implemented is also made evident from this point of view: $K_\pi$ generates pure scalar loops, while $\mathcal{B} K_h^{-1} \mathcal{B}$ generates mixed scalar-graviton loops. This distinguishes the different subcases: Horndeski sees a cancellation of large scalar loops $K_\pi^{(4,0)} = 0$, and directly has no large mixed loops $\mathcal{B}^{(3,0)} = 0$; GLPV has both types as $\mathcal{B}^{(3,0)} \neq 0$, but they cancel independently $\mathcal{B}^{(3,0)} [K_h^{(2,0)}]^{-1} \mathcal{B}^{(3,0)} = 0$; and DHOST has both types separately nonvanishing, and they cancel against each other, i.e. $K_\mathcal{S}^{(4,0)} = 0$.

From the considerations made in this paper, we conclude that WBG invariant theories can have a cutoff $\Lambda_\text{UV}$ as large as the strong coupling scale, allowing for example to justify the naturalness of DE theories with luminal tensor speed $c_T = 1$. Of course, there might be other reasons for the cutoff to be smaller. This include instabilities \cite{Sawicki:2024ryt} and/or loss of hyperbolicity \cite{Rossi:2026out} around certain backgrounds, superluminal propagation \cite{Serra:2022pzl}, positivity bounds \cite{Adams:2006sv,Bellazzini:2019xts}, and so on. On the other hand, in the nonlinear regime, effects such as Vainshtein screening my instead allow to raise the cutoff even further. Indeed, we see in Eq.~\eqref{TrlogS} that an acoustic metric $Z^{\mu\nu}$ that is $|Z| \gg 1$ pushes in the direction of smaller quantum effects altogether. This should be further studied in the future.

Other interesting directions include understanding the quantum equivalence we have found here between the various theories, at least from the point of view of the absence of large quantum corrections, in terms of the classical equivalence via field redefinitions. It would also be valuable to perform a similar analysis to the one presented here to the case of scalar-tensor theories that are cubic in $\nabla\nabla \phi$, of which the most general degenerate family is the cubic DHOST theory \cite{BenAchour:2016fzp}.

\section*{Acknowledgments}
\phantomsection
\addcontentsline{toc}{section}{Acknowledgments}

I thank Diego Mazzitelli, Ignacy Sawicki, Francesco Serra, and Enrico Trincherini for useful discussions, and especially Georg Trenkler for comments on the manuscript. I am also grateful to SNS and FZU for hospitality while part of this work was carried out. This work was supported by Consejo Nacional de Investigaciones Cient\'ificas y T\'ecnicas (CONICET).

\appendix

\section{Basis of tensors for $K_h$}\label{app:tensors}

Basis of rank-4 tensors with symmetry in the first pair, and second pair of indices, and exchange of each pair, constructed with $g_{\mu\nu}$, $\phi_\mu = \partial_\mu \phi$, and $k_\mu$:
\begin{subequations}
\begin{align*}
T_{1}^{\mu\nu,\alpha\beta}(\partial\phi,k) &= g^{\alpha\nu}g^{\beta\mu} + g^{\alpha\mu}g^{\beta\nu} \\
T_{2}^{\mu\nu,\alpha\beta}(\partial\phi,k) &= \phi^{\mu}(\phi^{\beta}g^{\alpha\nu} + \phi^{\alpha}g^{\beta\nu}) + \phi^{\nu}(\phi^{\beta}g^{\alpha\mu} + \phi^{\alpha}g^{\beta\mu}) \\
T_{3}^{\mu\nu,\alpha\beta}(\partial\phi,k) &= \phi^{\alpha}\phi^{\beta}\phi^{\mu}\phi^{\nu} \\
T_{4}^{\mu\nu,\alpha\beta}(\partial\phi,k) &= g^{\alpha\beta}g^{\mu\nu} \\
T_{5}^{\mu\nu,\alpha\beta}(\partial\phi,k) &= \phi^{\mu}\phi^{\nu}g^{\alpha\beta} + \phi^{\alpha}\phi^{\beta}g^{\mu\nu} \\
T_{6}^{\mu\nu,\alpha\beta}(\partial\phi,k) &= \phi^{\beta}(k^{\nu}g^{\alpha\mu} + k^{\mu}g^{\alpha\nu}) + k^{\beta}(\phi^{\nu}g^{\alpha\mu} + \phi^{\mu}g^{\alpha\nu}) \\
&\quad {} + \phi^{\alpha}(k^{\nu}g^{\beta\mu} + k^{\mu}g^{\beta\nu}) + k^{\alpha}(\phi^{\nu}g^{\beta\mu} + \phi^{\mu}g^{\beta\nu}) \\
T_{7}^{\mu\nu,\alpha\beta}(\partial\phi,k) &= k^{\nu}\phi^{\alpha}\phi^{\beta}\phi^{\mu} + k^{\mu}\phi^{\alpha}\phi^{\beta}\phi^{\nu} + k^{\beta}\phi^{\alpha}\phi^{\mu}\phi^{\nu} + k^{\alpha}\phi^{\beta}\phi^{\mu}\phi^{\nu} \\
T_{8}^{\mu\nu,\alpha\beta}(\partial\phi,k) &= k^{\beta}k^{\nu}g^{\alpha\mu} + k^{\beta}k^{\mu}g^{\alpha\nu} + k^{\alpha}k^{\nu}g^{\beta\mu} + k^{\alpha}k^{\mu}g^{\beta\nu} \\
T_{9}^{\mu\nu,\alpha\beta}(\partial\phi,k) &= k^{\mu}k^{\nu}\phi^{\alpha}\phi^{\beta} + k^{\alpha}k^{\beta}\phi^{\mu}\phi^{\nu} \\
T_{10}^{\mu\nu,\alpha\beta}(\partial\phi,k) &= (k^{\beta}\phi^{\alpha} + k^{\alpha}\phi^{\beta})(k^{\nu}\phi^{\mu} + k^{\mu}\phi^{\nu}) \\
T_{11}^{\mu\nu,\alpha\beta}(\partial\phi,k) &= k^{\beta}k^{\mu}k^{\nu}\phi^{\alpha} + k^{\alpha}k^{\mu}k^{\nu}\phi^{\beta} + k^{\alpha}k^{\beta}k^{\nu}\phi^{\mu} + k^{\alpha}k^{\beta}k^{\mu}\phi^{\nu} \\
T_{12}^{\mu\nu,\alpha\beta}(\partial\phi,k) &= k^{\alpha}k^{\beta}k^{\mu}k^{\nu} \\
T_{13}^{\mu\nu,\alpha\beta}(\partial\phi,k) &= k^{\mu}k^{\nu}g^{\alpha\beta} + k^{\alpha}k^{\beta}g^{\mu\nu} \\
T_{14}^{\mu\nu,\alpha\beta}(\partial\phi,k) &= (k^{\nu}\phi^{\mu} + k^{\mu}\phi^{\nu})g^{\alpha\beta} + (k^{\beta}\phi^{\alpha} + k^{\alpha}\phi^{\beta})g^{\mu\nu}
\end{align*}
\end{subequations}

\section{Gauge-dependent denominator of $K_\mathcal{S}$}\label{app:Delta-denom}

The denominator of $K_\mathcal{S}$ originates from the inversion of $K_h^{(4,0)}$. For the reduced $4 \times 4$ scalar block $K_{IJ}$, the inverse is formally $K^{-1} = adj(K)/det(K)$, with $adj(K)$ the adjugate matrix of $K_{IJ}$. Then, the denominator entering $K_\mathcal{S}$ is proportional to $det(K_{IJ})$, and some gauge-fixing factors. By inspection, we find it to be
\begin{eqnarray}
   k^4 \Delta_\xi(X,k) &=& \mybox{
4   (k_\mu \phi^\mu)^{4} X^{5} \alpha_{1}^{2} \alpha_{5} \xi + 12   (k_\mu \phi^\mu)^{4} X^{5} \alpha_{1} \alpha_{2} \alpha_{5} \xi + 8   (k_\mu \phi^\mu)^{2} X^{5} \alpha_{1}^{3} k^{2} \xi + 24   (k_\mu \phi^\mu)^{2} X^{5} \alpha_{1}^{2} \alpha_{2} k^{2} \xi + 4   (k_\mu \phi^\mu)^{2} X^{5} \alpha_{1}^{2} \alpha_{4} k^{2} \xi + 12   (k_\mu \phi^\mu)^{2} X^{5} \alpha_{1} \alpha_{2} \alpha_{4} k^{2} \xi - 4   (k_\mu \phi^\mu)^{4} X^{4} \alpha_{1}^{3} \xi - 8   (k_\mu \phi^\mu)^{4} X^{4} \alpha_{1}^{2} \alpha_{2} \xi + 4   (k_\mu \phi^\mu)^{4} X^{4} \alpha_{1}^{2} \alpha_{3} \xi - 3   (k_\mu \phi^\mu)^{4} X^{4} \alpha_{1} \alpha_{3}^{2} \xi + 4   (k_\mu \phi^\mu)^{2} X^{4} \alpha_{1} \alpha_{5} f k^{2} \xi + 4   (k_\mu \phi^\mu)^{2} X^{4} \alpha_{2} \alpha_{5} f k^{2} \xi - 16   (k_\mu \phi^\mu)^{2} X^{4} \alpha_{1}^{2} \mathit{f_X} k^{2} \xi - 80   (k_\mu \phi^\mu)^{2} X^{4} \alpha_{1} \alpha_{2} \mathit{f_X} k^{2} \xi - 16   (k_\mu \phi^\mu)^{2} X^{4} \alpha_{1} \alpha_{3} \mathit{f_X} k^{2} \xi + 8   X^{4} \alpha_{1}^{2} f k^{4} \xi + 8   X^{4} \alpha_{1} \alpha_{2} f k^{4} \xi + 4   X^{4} \alpha_{1} \alpha_{4} f k^{4} \xi + 4   X^{4} \alpha_{2} \alpha_{4} f k^{4} \xi - 32   X^{4} \alpha_{1} \mathit{f_X}^{2} k^{4} \xi - 32   X^{4} \alpha_{2} \mathit{f_X}^{2} k^{4} \xi - 16   (k_\mu \phi^\mu)^{4} X^{3} \alpha_{2} \alpha_{5} f \xi + 16   (k_\mu \phi^\mu)^{4} X^{3} \alpha_{1}^{2} \mathit{f_X} \xi + 32   (k_\mu \phi^\mu)^{4} X^{3} \alpha_{1} \alpha_{2} \mathit{f_X} \xi - 8   (k_\mu \phi^\mu)^{4} X^{3} \alpha_{1} \alpha_{3} \mathit{f_X} \xi - 4   (k_\mu \phi^\mu)^{2} X^{3} \alpha_{1}^{2} f k^{2} \xi - 16   (k_\mu \phi^\mu)^{2} X^{3} \alpha_{1} \alpha_{2} f k^{2} \xi + 12   (k_\mu \phi^\mu)^{2} X^{3} \alpha_{1} \alpha_{3} f k^{2} \xi - (k_\mu \phi^\mu)^{2} X^{3} \alpha_{3}^{2} f k^{2} \xi - 16   (k_\mu \phi^\mu)^{2} X^{3} \alpha_{2} \alpha_{4} f k^{2} \xi + 64   (k_\mu \phi^\mu)^{2} X^{3} \alpha_{2} \mathit{f_X}^{2} k^{2} \xi + 16   X^{3} \alpha_{1} f \mathit{f_X} k^{4} \xi + 16   X^{3} \alpha_{2} f \mathit{f_X} k^{4} \xi - 8   (k_\mu \phi^\mu)^{4} X^{2} \alpha_{1} \alpha_{3} f \xi + 4   (k_\mu \phi^\mu)^{4} X^{2} \alpha_{3}^{2} f \xi - 16   (k_\mu \phi^\mu)^{4} X^{2} \alpha_{1} \mathit{f_X}^{2} \xi - 32   (k_\mu \phi^\mu)^{4} X^{2} \alpha_{2} \mathit{f_X}^{2} \xi - 16   (k_\mu \phi^\mu)^{2} X^{2} \alpha_{1} f \mathit{f_X} k^{2} \xi + 32   (k_\mu \phi^\mu)^{2} X^{2} \alpha_{2} f \mathit{f_X} k^{2} \xi + 8   (k_\mu \phi^\mu)^{2} X^{2} \alpha_{3} f \mathit{f_X} k^{2} \xi - 8   X^{2} \alpha_{1} f^{2} k^{4} \xi - 8   X^{2} \alpha_{2} f^{2} k^{4} \xi - 6   (k_\mu \phi^\mu)^{4} X^{3} \alpha_{1} \alpha_{5} - 12   (k_\mu \phi^\mu)^{2} X^{3} \alpha_{1}^{2} k^{2} - 6   (k_\mu \phi^\mu)^{2} X^{3} \alpha_{1} \alpha_{4} k^{2} - 8   (k_\mu \phi^\mu)^{4} X \alpha_{5} f^{2} \xi + 16   (k_\mu \phi^\mu)^{4} X \alpha_{3} f \mathit{f_X} \xi - 8   (k_\mu \phi^\mu)^{2} X \alpha_{3} f^{2} k^{2} \xi - 8   (k_\mu \phi^\mu)^{2} X \alpha_{4} f^{2} k^{2} \xi + 48   (k_\mu \phi^\mu)^{2} X f \mathit{f_X}^{2} k^{2} \xi + 4   (k_\mu \phi^\mu)^{4} X^{2} \alpha_{1}^{2} - 2   (k_\mu \phi^\mu)^{2} X^{2} \alpha_{5} f k^{2} + 40   (k_\mu \phi^\mu)^{2} X^{2} \alpha_{1} \mathit{f_X} k^{2} - 4   X^{2} \alpha_{1} f k^{4} - 2   X^{2} \alpha_{4} f k^{4} + 16   X^{2} \mathit{f_X}^{2} k^{4} + 8   (k_\mu \phi^\mu)^{4} X \alpha_{5} f - 16   (k_\mu \phi^\mu)^{4} X \alpha_{1} \mathit{f_X} + 8   (k_\mu \phi^\mu)^{2} X \alpha_{1} f k^{2} + 8   (k_\mu \phi^\mu)^{2} X \alpha_{4} f k^{2} - 32   (k_\mu \phi^\mu)^{2} X \mathit{f_X}^{2} k^{2} - 8   X f \mathit{f_X} k^{4} + 16   (k_\mu \phi^\mu)^{4} \mathit{f_X}^{2} - 16   (k_\mu \phi^\mu)^{2} f \mathit{f_X} k^{2} + 4   f^{2} k^{4}   ,}
\end{eqnarray}
where we have expressed the result in terms of $k$. However, it is $0$-homogeneous in $k$, and therefore it contains only directional information owing to the isotropy-breaking background $\partial_\mu \phi$. For this reason, it may expressed solely in terms of the normalized wave covector $n_\mu = k_\mu/k$, where the norm $k$ is assumed nonzero, as it is referred to in the main text: $\Delta_\xi(X,n)$.

\bibliographystyle{utphys}
\bibliography{bibliography}

\end{document}